\documentclass[
  aps,prl,twocolumn,groupedaddress,
  bibnotes,footinbib,flushbottom
]{revtex4-1}
\usepackage[english]{babel}
\usepackage{graphicx}
\usepackage{amsmath,amssymb,amsbsy,amstext, amsthm, simplewick, amsfonts}
\usepackage{dcolumn}
\usepackage{hyperref}
\hypersetup{
    colorlinks=true,
    linkcolor=purple,
    filecolor=purple,      
    urlcolor=purple,
    citecolor=purple
    }
    
\usepackage{comment}
\usepackage{bm}
\usepackage{xcolor}
\usepackage{braket}
\usepackage{tensor}
\usepackage{soul}
\usepackage[normalem]{ulem}
\usepackage{tikz}
\usepackage{twemojis}
\definecolor{pyblue}{RGB}{31, 119, 180}
\definecolor{pyorange}{RGB}{255, 127, 14}
\definecolor{pygreen}{RGB}{44, 160, 44}
\definecolor{pyred}{RGB}{214, 39, 40}
\usetikzlibrary{intersections, calc, arrows.meta}
\usetikzlibrary{patterns}

\newcommand{\dd}{\mathrm{d}}

\def\mpl{M_{\rm Pl}}

\usepackage{colortbl}
\definecolor{pyblue}{RGB}{31, 119, 180}
\definecolor{pyred}{RGB}{214, 39, 40}
\definecolor{pygreen}{RGB}{44, 160, 44}

\begin{document}

\begin{flushright}
CERN-TH-2026-376
\end{flushright}

\title{A complete calculation of the inflationary one-loop power spectrum with enhanced small-scale fluctuations}
\author{Matteo Braglia$^1$, Sebastián Céspedes$^{2,3}$
and Lucas Pinol$^4$}

\email[$^1$\protect\twemoji{santa}\ ]{matteo.braglia@cern.ch}

\email[$^{2,3}$\protect\twemoji{christmas_tree}\ ]{scespede@uchile.cl}

\email[$^4$\protect\twemoji{gift}\ ]{lucas.pinol@phys.ens.fr}

\affiliation{$^1$Theoretical Physics Department, CERN, 1211 Geneva 23, Switzerland\\
$^2$Departamento de F\'isica, Facultad de Ciencias, Universidad de Chile\\
$^3$Abdus Salam Centre for Theoretical Physics,
Imperial College London, London, SW7 2AZ, UK\\
$^4$Laboratoire de Physique de l’École Normale Supérieure,
ENS, CNRS, Université PSL,\\
Sorbonne Université, Université Paris Cité, F-75005, Paris, France
}

\begin{abstract}
We present the first complete calculation of the one-loop power spectrum of the curvature perturbation for arbitrary deviations from slow-roll (SR).
We identify the dominant cubic and quartic interactions in canonical single-field models, and we show that both tadpoles and UV divergences can be renormalized by a shift in the first SR parameter $\epsilon$.
IR divergences vanish once we consider 
the local curvature perturbation $\zeta_{\rm loc}$ measured by comoving observers.
We write convergent 
in-in integrals for any time-dependence of the background, and numerically solve them for two popular scenarios featuring a strong enhancement of small-scale fluctuations: a transient Ultra-Slow-Roll (USR) stage and a localized oscillatory feature.
At large scales,
loop corrections decay as $p^2$ and are thus always negligible.
However, they can be sizeable at small scales, and we use this to set perturbativity bounds:
for a transient USR stage amplifying the tree-level power spectrum up to $\mathcal{P}_\zeta\sim\mathcal{O}(0.1)$, perturbation theory is never violated, while oscillatory features are tightly constrained.
\end{abstract}
\maketitle

\paragraph*{\bf Introduction.}
Large departures from slow-roll (SR) can amplify primordial scalar fluctuations on scales
smaller than those probed by the Cosmic Microwave Background (CMB) potentially seeding primordial black holes and generating a stochastic
background of scalar-induced gravitational waves, see e.g.~\cite{Ozsoy:2023ryl} for a review.
They also boost self-interactions of the
curvature perturbation, raising a basic question:
{\em do loop corrections remain subdominant to the tree-level spectrum when both fluctuations and their  interactions are enhanced?}
This question has motivated an extensive debate following~\cite{Cheng:2021lif,Inomata:2022yte,Kristiano:2022maq}.

Addressing this question requires a consistent calculation of
equal-time correlation functions in the in-in formalism~\cite{Weinberg:2005vy}.
The relevant interactions must be identified~\cite{Braglia:2025cee,Braglia:2025qrb} with careful
attention to contributions from total time derivatives~\cite{Braglia:2024zsl,Kawaguchi:2024lsw,Burrage:2011hd,Arroja:2011yj,Rigopoulos:2011eq}.
Tadpole contributions and the associated counterterms must
be included consistently with background renormalization~\cite{Pimentel:2012tw,Fumagalli:2024jzz,Braglia:2025cee,Braglia:2025qrb,Inomata:2025bqw,Inomata:2025pqa,Cintia:2026qds,Cintia:2026rkx,Braglia:2026fzp,Kristiano:2025ajj},
and ultraviolet (UV) divergences must be removed to obtain
a finite prediction~\cite{Senatore:2009cf,Fumagalli:2026alc,Ballesteros:2024zdp,Ballesteros:2024cef,Ballesteros:2025nhz,Ballesteros:2026fwo,Braglia:2025cee,Braglia:2025qrb}.
In addition, these interactions introduce infrared (IR) divergences~\cite{,Braglia:2025cee,Braglia:2025qrb}, that equally need to be addressed to obtain a predictive result \cite{Byrnes:2010yc,Gerstenlauer:2011ti,Senatore:2012nq}. 
Evaluating the resulting nested time
and momentum integrals is particularly challenging in
backgrounds with rapid time dependence, especially when
the mode functions must be continued to arbitrary spatial
dimension for dimensional regularization~\cite{Ballesteros:2024cef,Ballesteros:2025nhz,Braglia:2026fle,Ballesteros:2026fwo}.

In this {\em Letter}, we address all these issues and present the first complete calculation
of the renormalized one-loop power spectrum of the local
curvature perturbation across the full range of scales,
including the amplified peak, for both a transient USR phase
and a resonant amplification by an oscillatory feature.
We work in the effective field theory (EFT) of inflationary
fluctuations~\cite{Cheung:2007st}, whose scalar degree of
freedom is the Goldstone boson $\pi(t,\vec{x})$, in the
decoupling limit $\epsilon\equiv-\dot H/H^2\ll1$ and
$H^2/M_{\rm Pl}^2\ll1$.
Since our calculation combines many physical effects, we start by discussing the general strategy.
\begin{itemize}
    \item Cubic interactions generate tadpoles that encode
    the backreaction of fluctuations on the background.
    Cancelling them with EFT counterterms also induces
    quadratic interactions fixed by the non-linearly
    realized symmetries. These contributions must be
    included together with the diagrams built from cubic
    and quartic vertices
    \cite{Pimentel:2012tw,Braglia:2025cee,Braglia:2025qrb}.

    \item We identify the ultraviolet (UV) part of the loop
    integrand using dimensional regularization combined with a WKB expansion of the internal modes~\cite{Kristiano:2025ajj,Ballesteros:2025nhz,Ballesteros:2026fwo,Braglia:2026fle,Braglia:2026fzp}, which does not require their full analytical solution.
    In $d=3+\delta$ spatial dimensions, with $P^{\rm 1L}_\pi(p,\tau)=\int_0^\infty\!\dd k\,F_\delta(k)$, we subtract and add
    these divergences
    above an auxiliary scale $k_\star$~\footnote{Our results are $k_\star$-independent for any value of $k_\star>2p$, where $p$ is the external momentum. In particular, in contrast with the ``fake UV cut-off'' introduced in~\cite{Ballesteros:2024cef,Ballesteros:2025nhz} and used in~\cite{Braglia:2025cee,Braglia:2025qrb,Braglia:2026fle}, $k_\star$ does not have to be large.}:
    \begin{align}
    \int_{k_\star}^{\infty}\!\dd k F_\delta(k)
    =\int_{k_\star}^{\infty}\!\dd k
    [F_\delta(k)-F_\delta^{\rm UV}(k)]+\int_{k_\star}^{\infty}\dd k
    F_\delta^{\rm UV}(k).
    \nonumber
    \end{align}
    The first integral is convergent and thus evaluated
    at $\delta=0$. The second is computed analytically,
    retaining both its
    UV pole $\propto \delta^{-1}$ and finite contributions. EFT quadratic counterterms are identified by reading the pole coefficient,
    yielding UV-finite expressions
    in the renormalized theory.

    \item We express the one-loop power spectrum in terms of the local
    curvature perturbation $\zeta_{\rm loc}$ measured
    by comoving observers. This removes the contribution
    fixed by the long-wavelength consistency relation
    and cancels the IR divergences~\cite{Urakawa:2010it,Urakawa:2010kr,Senatore:2012nq} in the $\int_{0}^{k_\star}\dd k$ part.
\end{itemize}
This procedure gives a general expression for the
renormalized local power spectrum in terms of UV- and
IR-finite in-in integrals, valid for arbitrary background
time dependence, see~\cite{Ballesteros:2026fwo} for a similar approach.
We evaluate these integrals numerically in the two representative
models—a
transient ultra-slow-roll (USR) phase~\cite{Garcia-Bellido:2017mdw,Ballesteros:2017fsr,Ragavendra:2023ret} and subhorizon
amplification driven by an oscillatory feature (OF)~\cite{Cai:2019jah,Cai:2019bmk,Zhou:2020kkf,Peng:2021zon}—
for which analytical mode functions are unavailable.
The full momentum dependence allows us to address the
impact of small-scale amplification on large-scale
observables and to derive perturbativity bounds~\cite{Cheng:2021lif,Inomata:2022yte,Kristiano:2022maq,Riotto:2023hoz,Firouzjahi:2023aum,Motohashi:2023syh,Franciolini:2023lgy,Tasinato:2023ukp,Cheng:2023ikq,Fumagalli:2023hpa,Maity:2023qzw,Davies:2023hhn,Iacconi:2023ggt,Inomata:2024lud,Firouzjahi:2024psd,Caravano:2024tlp,Ballesteros:2024zdp,Kristiano:2024vst,Kawaguchi:2024rsv,Fumagalli:2024jzz,Caravano:2024moy,Firouzjahi:2024sce,Sheikhahmadi:2024peu,Inomata:2025bqw,Fang:2025vhi,Firouzjahi:2025gja,Firouzjahi:2025ihn,Inomata:2025pqa,Iacconi:2026uzo,Li:2026vrn,Ema:2026dop,Artigas:2026vfi}.
As we show below, the long-wavelength behaviour of the
loop corrections is universal, whereas perturbative
control at the amplified scales depends on the specific mechanism.

\vspace{5pt}
\paragraph*{\bf Bare theory.}
We work within the EFT of inflationary fluctuations, truncated to the lowest possible number of operators compatible with a cosmological background,
\begin{equation}
S = \int \mathrm{d}^4x \, \sqrt{-g} \left[ \frac{M_{\rm Pl}^2}{2} f(t) R - \mpl^2 \Lambda(t) - c(t)\, g^{00} \right]\,.
\end{equation}
Choosing $f = 1,\, c(t) = -M_{\rm Pl}^2 \dot{H},\, \Lambda(t) = 3H^2 + \dot{H}$ cancels the one-point functions at tree level and enforces fluctuations to be defined around a homogeneous universe verifying Friedmann equations~\cite{Creminelli:2006xe,Cheung:2007st}.
With $H \simeq {\rm const}$, this minimal choice corresponds to the theory of fluctuations in single-field inflation with canonical kinetic terms, in the Einstein frame.
The fluctuating Goldstone boson $\pi(t,\vec{x})$ is restored through the familiar Stückelberg trick, which in the decoupling limit  reads
\begin{equation}
    f(t) \to f(t+\pi), \qquad g^{00} \to -1 -2\dot{\pi} - \dot{\pi}^2 + \frac{(\partial_i \pi)^2}{a^2} \,.
\end{equation}
The free Hamiltonian is
\begin{equation}
\label{eq:H_free}
a\mathcal{H}_{\rm free} = a^4 \epsilon H^2 M_{\rm Pl}^2 \left(\dot{\pi}^2+\frac{(\partial_i \pi)^2}{a^2}\,\right),
\end{equation}
and the interactions entering the conformal time in-in integrals~\cite{Braglia:2025cee,Braglia:2025qrb}:
\begin{align}
    a\mathcal{H}^{(3)}_{\rm int} &= -a^4 \epsilon \eta H^3 M_{\rm Pl}^2 \pi \left[ \dot{\pi}^2 - \frac{(\partial_i \pi)^2}{a^2} \right]\,, \\
    a\mathcal{H}^{(4)}_{\rm int} &= \frac{a^4}{2} \epsilon \eta H^4 M_{\rm Pl}^2 \pi^2 \left[ (\eta - \eta_2) \dot{\pi}^2 + (\eta + \eta_2) \frac{(\partial_i \pi)^2}{a^2} \right]\,,\nonumber
\end{align}
where  $\eta=\dot{\epsilon}/(H \epsilon)$, $\eta_2 = \dot{\eta}/(H \eta)$ and fields are understood in the interaction picture, i.e. mode functions evolve according to $\mathcal{H}_{\rm free}$.
These are the leading-order cubic and quartic interactions in the general class of single-field models with canonical kinetic terms, in a consistent expansion in $\epsilon \ll 1$ as required by the decoupling limit we have assumed.
They generate one-loop corrections to the free power spectrum of $\pi$ through two insertions of cubic vertices and one insertion of a quartic vertex.

\vspace{5pt}
\paragraph*{\bf Backreaction.}
We consider together the effects of cubic interactions, and those of one-point counter-terms generated from radiative corrections to the EFT operators~\footnote{As in~\cite{Braglia:2025cee,Braglia:2025qrb}, the term $\delta c(t+\pi)$ that comes from the zeroth order $g^{00}=-1$ is absorbed into $\delta\Lambda(t+\pi)$.} via $c(t) \rightarrow c(t) + \delta c(t),\,\Lambda(t)\rightarrow \Lambda(t) + \delta \Lambda(t)$, $a\mathcal{H}^{(1)}_{\rm int} = \mu^\delta a^{4+\delta} \left( M_{\rm Pl}^2 \, \delta\dot{\Lambda} \, \pi - 2 \, \delta c \, \dot{\pi} \right)$, on the one-point correlator:
\begin{multline}
\label{eq:tadpoles}
\frac{\langle \pi_{\vec{p}}(\tau) \rangle}{(2\pi)^{3+\delta} \delta^{(3+\delta)}(\vec{p})} = \int_{-\infty}^{\tau} \mathrm{d}\tau_1 \, \mu^\delta a^{2+\delta} M_{\rm Pl}^2 \bigg\{ - 2 E_1 \Big[ \frac{a \, \delta c}{M_{\rm Pl}^2} \\
\quad + \epsilon\eta H^3 \, \mathcal{I}_{01} \Big] 
+ E_0 \Big[ a^2 \delta\dot{\Lambda} - \epsilon\eta H^3 \left( \mathcal{I}_{11} - \mathcal{I}_{\nabla} \right) \Big] \bigg\}\,.
\end{multline}
Where we have defined
\begin{align}
    \left( I_{00}, I_{01}, I_{11}, I_{\nabla} \right) &= \left( |\pi_k|^2, \ \mathrm{Re}\left(\pi_k' \pi_k^*\right), \ |\pi_k'|^2, \ k^2 |\pi_k|^2 \right) \nonumber \,, \\  \mathcal{I}_X(\tau_1) &= \int \frac{\mathrm{d}^d k}{(2\pi)^d} \, I_X(k, \tau_1)\,, \nonumber \\
    E_a(\tau,\tau_1) & = -2 \, \mathrm{Im}\left[ \pi_p^*(\tau) \, \partial_{\tau_1}^a \pi_p(\tau_1) \right]\,.
\end{align}
Noticing that $E_1=\partial_{\tau_1}E_0$ and $E_{0}(\tau,\tau)=0$, we can read from Eq.~\eqref{eq:tadpoles} the tadpole cancellation condition up to an arbitrary boundary term parametrised by $\delta\epsilon$:
\begin{align}
\delta c&=-\frac{\epsilon\eta H^3M_{\rm Pl}^2}{a}\,\mathcal{I}_{01}+M_{\rm Pl}^2H^2\,\delta\epsilon\,,\nonumber\\
\delta\dot\Lambda&=\frac{\epsilon\eta H^3}{a^2}\,\big(\mathcal{I}_{11}-\mathcal{I}_\nabla\big)
-\frac{2}{a^{3+\delta}}\frac{\dd}{\dd t}\Big(a^{3+\delta}H^2\,\delta\epsilon\Big)\,.
\label{eq:tadpole_sol}
\end{align}
Eq.~\eqref{eq:tadpole_sol} generalizes the backreaction solutions for de Sitter (dS) mode functions obtained in~\cite{Braglia:2025cee,Braglia:2025qrb} to any inflationary background.
In these works, the stronger condition that effective one-point interactions vanish as an operator (which requires $\delta \epsilon(t) =0$) was used to ensure that all non-1PI diagrams involving effective one-point interactions vanish.
For the moment we set $\delta \epsilon(t)=0$ and denote the corresponding solution as $\delta c_0, \delta \Lambda_0$.

Because the operators $\delta c(t)$ and $\delta \Lambda(t)$ are functions of time, non-linearly realized symmetries force them to generate additional quadratic operators with fixed size, to be considered consistently at one-loop order~\footnote{
The last row is not present in~\cite{Braglia:2025cee,Braglia:2025qrb}, where $\delta c$ was constant so it was absorbed into a shift of $\epsilon$. 
}:
\begin{align}
\label{eq:tadpole-induced}
    a \mathcal{H}^{(2)}_{{\rm int},\delta \epsilon =0} =  \mu^\delta a^{4+\delta} &  \left\{ 
     \frac{M_{\rm Pl}^2}{2} \delta\ddot{\Lambda}_0 \, \pi^2 
     - 2 \left( \delta\dot{c}_0 - H\eta \, \delta c_0 \right) \pi \dot{\pi}   \right. \nonumber  \\
     & \left. + \,
    \delta c_0 \left[ \frac{(\partial_i \pi)^2}{a^2} - \dot{\pi}^2 \right]  \right\} \,. 
\end{align}
These tadpole-induced counter-terms were instrumental in proving the freezing of the one-loop curvature power spectrum in~\cite{Braglia:2025qrb} for dS mode functions; for arbitrary backgrounds, we show below that they are also critical to ensuring a consistent UV renormalization within the EFT.
One-loop contributions including backreaction, before renormalization, read
\begin{equation}
    \label{eq:1loop-intengrand}
    F_\delta(k) = \bar{F}_{33,\delta}(k)+F_{4,\delta}(k)+F_{2,\delta}(k)\,,
\end{equation}
where the diagram with two cubic vertices requires careful integration over the angular variable $s=\hat{k}\cdot\hat{p}$ as 
$$\bar F_{33,\delta}(k)=\frac{\Gamma\!\big(\frac d2\big)}{\sqrt\pi\,\Gamma\!\big(\frac{d-1}{2}\big)}\int_{-1}^{1}\!\dd s\,(1-s^2)^{\delta/2}\,\Theta(k,s)\,F_{33,\delta}(k,s)$$
and $\Theta(k,s)= 2\,\theta(p-k)\,\theta\big(p/2k-s\big) + \theta(k-p)\,\theta\big(k/2p-s\big)$ though note that $\Theta=1$ for $k>2p$, the only range where $\delta\neq0$ is needed.
Explicit expressions for $F_{4,\delta}(k),F_{2,\delta}(k), F_{33,\delta}(k,s)$ are shown in App.~\ref{app:explicit-expressions-all-contrib}.

\begin{figure*}[t]
    \centering
    \includegraphics[width=\textwidth]{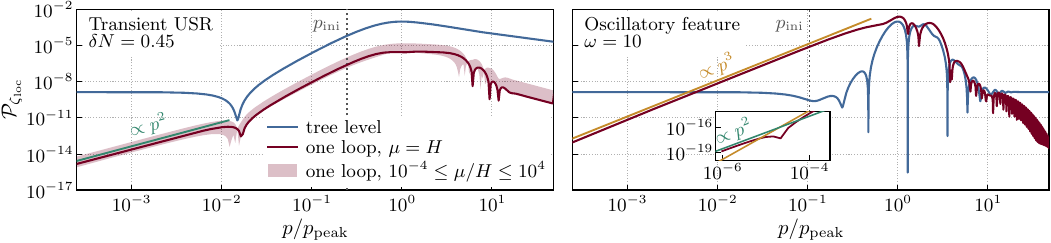}
    \vspace{-0.7cm}
    \caption{Power spectrum of the local curvature perturbation at tree (blue line) and one-loop ($\mu=H$, red line) levels, for a tree-level peak value $\mathcal{P}_{\rm peak}=10^{-3}$. The effect of varying the renormalization scale $\mu/H$ is shown as a shaded area (hidden behind the line in the right panel).
    We also plot the scale $p_{\rm ini}$ that crosses the Hubble radius when SR starts to be violated, and the scalings $p^2$ and $p^3$ at small $p$.
   Left:  USR scenario with  $\delta N = 0.45$ .     Right: OF scenario  $\omega = 10$.}  
    \label{fig:powerspectrum}
\end{figure*}

\paragraph*{\bf UV divergences and renormalization.}
We are now in a position to identify the UV-divergent pieces in $F_\delta^{\rm UV}(k)$.
The interaction picture fields $v_k = z_\delta \, \pi_k$ verify the Sasaki-Mukhanov equation 
\begin{equation}
\label{eq:MS}    v_k'' + \left( k^2 - \frac{z_\delta''}{z_\delta} \right) v_k = 0\,, \quad \frac{z_\delta}{(a \mu)^{\delta/2}} = a H M_{\rm Pl} \sqrt{2\epsilon}\,.
\end{equation}
For UV modes inside the $k$-integral, for which $k^2\gg \big\vert z_\delta''/z_\delta\big\vert$, this equation can be solved using the WKB ansatz
 $v_k(\tau) =  \exp\left[ -i \int^{\tau} W_k(\tau_1) \, \mathrm{d} \tau_1 \right]/\sqrt{2 W_k(\tau)}$, even for strong deviation from dS. Inserted in~\eqref{eq:MS}, the perturbative solution is
\begin{equation}
\label{eq:WKB}
    W_k = k - \frac{1}{2k} \frac{z_\delta''}{z_\delta} + \frac{1}{8k^3} \left[ \left( \frac{z_\delta''}{z_\delta} \right)'' - \left( \frac{z_\delta''}{z_\delta} \right)^2 \right] + \ldots
\end{equation}
This procedure is sufficient to directly identify the divergent pieces in all single-vertex contributions.
For example, $I_{00}^{\rm UV}  = (4z_\delta^2 k^3)^{-1}\left[2 k^2+z_\delta''/z_\delta\right]$.
The first term gives a quadratic divergence, the second a logarithmic one.
Higher-order terms give convergent contributions to the momentum integral $\mathcal{I}_{00}(\tau_1)$.
Diagrams involving two cubic vertices are technically more involved; we show in App.~\ref{app:double-cubic} that using iterated integrations by parts, the UV-divergent pieces can also be recast as a single-time integral.

Summing over all contributions, we find
$F_{\delta}^{\rm UV}(k)=F_0^{[1]}k^{1+\delta}+F_0^{[0]}\,k^{\delta}+\left(F^{[-1]}_{0}+ \delta F^{[-1]}_{(1)}\right)k^{-1+\delta}$ 
with
\begin{align}
\label{eq:pole-coeff}
    F_0^{[-1]} &= \int_{- \infty}^\tau \dd \tau_1 \frac{a^2H^4}{32 \pi^2}\,\eta(\eta+2\eta_2)b_0\left( p^2 E_{00} -  E_{11}\right) \,, \nonumber \\
    E_{ab}&= -2 \, \mathrm{Im}\left\{ \left[ \pi_p^*(\tau) \right]^2 \partial_{\tau_1}^a \pi_p(\tau_1) \, \partial_{\tau_1}^b \pi_p(\tau_1) \right\}\,,
\end{align}
and $b_0 = z_0''/(a^2 H^2 z_0 )= 2+3\eta/2+\eta^2/4+\eta\eta_2/2$.
The explicit expressions for $F_0^{[1]}, F_0^{[0]}, F^{[-1]}_{(1)}$ are shown in App.~\ref{app:explicit-expressions-all-contrib}.
Quartic divergences have cancelled after summing all diagrams, and the linear divergence $\propto F^{[0]}_0$ vanishes at late times.
With these ingredients, the integral $\int_{k_\star}^\infty \dd k [F_\delta(k)-F^{\rm UV}_\delta(k)]$ contains no pole and can be evaluated using exact mode functions at $\delta=0$.
Finally, performing the remaining $\int_{k_\star}^\infty \dd k F^{\rm UV}_\delta(k)$ integral gives finite contributions, $ - k_\star^2F^{[1]}_0/2-k_\star F^{[0]}_0 - F_0^{[-1]} \ln k_\star-F^{[-1]}_{(1)}$, and a UV pole $ - F_0^{[-1]} \delta^{-1}$ whose single-time-integrand is only proportional to $p^2 E_{00} - E_{11}$.
This implies that after taking into account all different effects,  no mass counterterms are needed, in agreement with the symmetries of the EFT.

The UV pole is thus removed by a counter-term with the specific combination $(\partial_i \pi)^2/a^2-\dot{\pi}^2$,
which is precisely given by the operator $\delta \epsilon(t)$ that is the remaining freedom in the tadpole condition~\eqref{eq:tadpole_sol}.
Indeed, the net effect of keeping an arbitrary $\delta \epsilon(t) \neq 0$, is to add
\begin{equation}
\label{eq:H2deps}
    a \mathcal{H}^{(2)}_{{\rm int},\delta \epsilon\neq0} =  
    \mu^\delta a^{4+\delta} H^2 \mpl^2 \delta \epsilon \left[ \frac{(\partial_i \pi)^2}{a^2} - \dot{\pi}^2 \right]\,
\end{equation}
 to Eq.~\eqref{eq:tadpole-induced}. Here, care must be taken with total time derivative interactions~\cite{Braglia:2024zsl}, see App.~\ref{app:delta-epsilon}.
Choosing $\delta \epsilon = \delta^{-1}[H^2\,\eta\,(\eta+2\eta_2)\,b_0]/(64\pi^2 M_{\rm Pl}^2)$ removes the pole in~\eqref{eq:pole-coeff} and generates, as a finite term, $F^{[-1]}_{0}$ of Eq.~\eqref{eq:pole-coeff} but with an additional factor $\ln[\mu \, a(\tau_1)]$ under its $\tau_1$-integral, thus leaving UV-safe integrands at all times.

\paragraph*{\bf IR divergences and the local curvature perturbation.} Cosmological observers do not directly access correlation functions of $\pi$. Rather, they measure local values of the curvature perturbation $\zeta = -H \pi + \mathcal{O}(\pi^2)$~\cite{Lyth:2007jh,Urakawa:2009my,Giddings:2010nc,Byrnes:2010yc,Urakawa:2010it,Giddings:2011zd,Senatore:2012nq}. In particular, large-scale fluctuations of $\zeta$ and its gradients simply rescale the ``background'' around which a local observer defines fluctuations; instead, second derivatives do generate a gravitational tidal effect~\cite{Creminelli:2011rh,Pajer:2013ana,Dai:2015rda}.
This residual large-gauge ambiguity is intimately related to Ward identities and their consequences for correlation functions in the form of consistency relations~\cite{Maldacena:2002vr,Creminelli:2004yq,Cheung:2007sv,Tanaka:2011aj,Creminelli:2012ed,Pajer:2013ana,Senatore:2012wy,Pimentel:2013gza,Berezhiani:2013ewa}.
In the power spectrum, without having to solve any integral, dilation symmetry imposes a universal logarithmic IR divergence, $P^{\rm 1L}_{\zeta}(p)/H^2 \supset \int_0^p \dd k \, F^{\rm IR}(k)$, with~\cite{Giddings:2010nc,Byrnes:2010yc,Senatore:2012nq}
\begin{equation}
    F^{\rm IR}(k) = \frac{1}{H^2} \frac{2\pi^2}{p^3}\,\frac{\,\mathcal{P}^{\rm tree}_\zeta(k)}{2k}\,\frac{\dd^2\mathcal{P}^{\rm tree}_\zeta(p)}{\dd(\ln p)^2}\,,
\end{equation}
where dimensionless power spectra are defined as $\mathcal{P}=[p^3/(2\pi^2)]P$~\footnote{As a particular case—at leading order in SR, consistently neglecting $\epsilon \ll 1$ and tracking the IR divergence with a comoving cutoff $\Lambda_{\rm IR}$—we get $\mathcal{P}^{\rm 1L}_{\zeta}/\big(\mathcal{P}^{\rm tree}_\zeta\big)^2\supset [\eta(\eta-\eta_2)/2]\,\ln(p/\Lambda_{\rm IR})$: this coefficient exactly matches the explicit analytical calculation with dS mode functions of~\cite{Braglia:2025cee,Braglia:2025qrb}.}.

At late times, the curvature perturbation in the coordinates of a local observer is not sensitive to these long modes~\cite{Urakawa:2010it,Byrnes:2010yc,Giddings:2011zd,Senatore:2012nq}:
\begin{equation}
    \zeta_{\rm loc}\big(e^{\bar\zeta}\,\vec{x}\big)\equiv\zeta(\vec{x})-\bar\zeta\,,
\end{equation}
where $\bar\zeta$ is the value of the modes of $\zeta$ that are longer than the one considered, $k<p$ in Fourier space.
Its one-loop spectrum is that of $\zeta$ without the IR term of the modes $k<p$, analogous to the bispectrum $B_{\zeta_{\rm loc}}(k,p,p)$, which is the one of $\zeta$ without the term fixed by the consistency relation in the squeezed limit $k<p$~\cite{Tanaka:2011aj,Pajer:2013ana}.
Putting everything together, we find: 
\begin{align}
&\mathcal{P}^{\rm 1L}_{\zeta_{\rm loc}}(p)=\lim_{\tau\to 0} \frac{p^3 H^2}{2\pi^2} \bigg\{\int_0^{k_\star}\!\dd k\,\Big[F_0-\theta(p-k)\,F^{\rm IR}\Big] \label{eq:Ploc}\\
&+\int_{k_\star}^{\infty}\!\dd k\,\Big[F_0-F_0^{\rm UV}\Big] - \frac{k_\star^2}{2}F^{[1]}_0-k_\star F^{[0]}_0 -F^{[-1]}_{(1)} \nonumber \\
&-\int_{-\infty}^{\tau}\!\dd\tau_1\,\frac{a^2H^4}{32\pi^2}\,\eta(\eta+2\eta_2)\,b_0\big(p^2E_{00}-E_{11}\big)\ln\frac{k_\star}{\mu\,a(\tau_1)}\bigg\}\,. \nonumber
\end{align}
{\em This is our main result.}
It expresses the late-time, one-loop, renormalized power spectrum of the local curvature perturbation as seen by comoving observers, in terms of UV\&IR-safe integrals, for any external momentum $p$. It is immediate to check that $\partial \mathcal{P}^{\rm 1L}_{\zeta_{\rm loc}}/\partial k_\star = 0$.

\vspace{3pt}
\paragraph*{\bf Loop with enhanced small-scale fluctuations.} 
We now apply our method to two different scenarios, a transient USR and an OF, which we model through the following time-dependence of $\epsilon$:
\begin{align}
    \frac{\epsilon_{\mathrm{USR}}(N)}{\epsilon_0}
    &=
      \frac{\cosh\!\left(\frac{N-N_2}{\delta N}\right)^{(p+r)\,\delta N/2}}
           {\cosh\!\left(\frac{N-N_1}{\delta N}\right)^{p\,\delta N/2}\cosh\!\left(\frac{N-N_3}{\delta N}\right)^{r\,\delta N/2}},\\   
    \frac{\epsilon_{\mathrm{res}}(N)}{\epsilon_0}
    &=\exp\!\bigl[A_{\mathrm R} \mathcal{W}(N)\cos(\omega N+\phi)\bigr],
\end{align} where $N=\ln a/a(0)$ and $\mathcal{W}(N)$ is a window function to localize the OF, see App.~\ref{app:models}.
These parametrizations reproduce the profiles of $\epsilon$ in~\cite{Franciolini:2023lgy} and~\cite{Inomata:2022yte} respectively. Higher-order SR parameters are obtained through repeated derivations of the formulae above. In our calculation, $H$ is kept constant, which is accurate for $\epsilon_0=10^{-6}$ we assume.

For both scenarios, we show the tree-level (blue line) and one-loop ($\mu=H$, red line) power spectra in Fig.~\ref{fig:powerspectrum}, fixing the the tree level peak amplitude to $\mathcal{P}_{\rm peak} = 10^{-3}$.
We quantify the dependence of our results on the renormalization scheme by varying $\mu$ across several orders of magnitude—see the shaded red area.
In the left panel, we show a transient USR stage with smooth transitions $\delta N = 0.45$.
The loop correction vanishes as $p^2$ at small momenta, thus leaving CMB scales completely unaffected by the small-scale amplification.
This large-scale decoupling is consistent with the cancellation of the scale-invariant contribution reported in~\cite{Iacconi:2023ggt,Fumagalli:2023zzl,Inomata:2024lud,Kawaguchi:2024rsv,Inomata:2025bqw,Inomata:2025pqa,Iacconi:2026uzo}, but we are the first to compute the surviving $p^2$ term~\footnote{A $p^2$ behaviour at large scales was also mentioned in~\cite{Tasinato:2023ukp,Braglia:2026fle}.}.
Instead, it is inconsistent with the non-SR-suppressed scale-invariant component reported  in~\cite{Kristiano:2022maq,Motohashi:2023syh,Firouzjahi:2023ahg,Franciolini:2023lgy,Cheng:2023ikq,Maity:2023qzw,Firouzjahi:2023bkt,Davies:2023hhn,Ballesteros:2024zdp,Kristiano:2024vst,Kristiano:2025ajj}.
Had we not assumed $\eta=0$ before the feature, ordinary SR-suppressed loop corrections would bring additional, but parametrically suppressed, scale-invariant contributions to our results at large scales~\cite{Braglia:2025cee,Braglia:2025qrb}.
In contrast to all previous works, we remind that our procedure is the first to consistently treat all cubic and quartic interactions with exact mode functions, include backreaction and the UV renormalisation of the theory, and consider local observers insensitive to IR divergences.
More generally, in this example, the loop correction remains smaller than the tree for all $p$ values, and the $\ln \mu$-dependence is visible, though weak, as expected.
The right panel shows the OF case for a frequency $\omega = 10$.
This time, we observe a large growth with $p^3$ scaling up to the peak, largely overcoming tree-level predictions and signalling a loss of perturbative control.
The existence of this ``volume-suppressed'' contribution was mentioned in~\cite{Riotto:2023hoz,Fumagalli:2023zzl,Iacconi:2023ggt,Inomata:2024lud,Iacconi:2026uzo,Ema:2026dop,Artigas:2026vfi} to argue about its negligible impact at large scales in transient USR, while for this model it actually dominates over a wide range of scales.
In an insert, we show that at small enough $p$, the universal $p^2$ scaling is recovered, and CMB predictions are safe again.
This time, the variation of $\mu$ does not visibly affect the loop, thus confirming the importance of predicting finite terms in inflationary loop calculations, as they may not all be removed by local counter-terms.
In a companion article~\cite{WIP}, we further explore the competition between the ``gradient'' $p^2$ and the ``noise'' $p^3$ scaling at small momenta and we show they are universal features of one-loop corrections from localized interactions. Moreover, we identify which sub-diagrams are responsible for them and explain the role of super-horizon versus sub-horizon growth of fluctuations.

\begin{figure*}
    \centering
    \includegraphics[width=\textwidth]{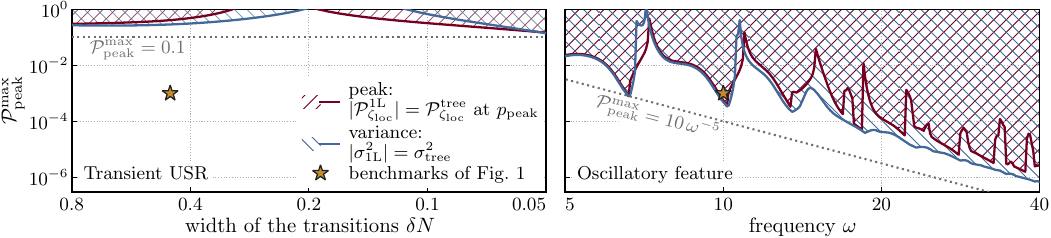}
    \vspace{-0.7cm}
    \caption{Region of parameter space excluded by perturbativity, for $\mu=H$. 
    Red and blue-crossed regions correspond to the Fourier peak and real-space criteria explained in the main text. The benchmarks of Fig.~\ref{fig:powerspectrum} are shown with stars.
    The $y$-axis is the maximum value of $\mathcal{P}_{\rm peak}$.
    Left: the transient USR scenario is only loosely bounded
    with a mild dependence on the width of the transitions $\delta N$.
    Right: the OF scenario
    is tightly constrained with a strong frequency $\omega$-dependence.    }
    \label{fig:param_scan}
\end{figure*}

In Fig.~\ref{fig:param_scan}, we vary the parameters of both models and show the regions excluded by perturbativity, following the two criteria used in~\cite{Braglia:2026fle}, both understood in absolute values, since loops can be negative.
The Fourier space criterion is simply that the loop correction be smaller than the tree at its peak momentum $p_{\rm peak}$.
The real-space criterion is that the real-space correlation function at equal points of the loop be smaller than that of the tree, where $\sigma^2_{X} = \xi_X(0)$ with $\xi_X(r) = \int \dd \ln p \, \mathcal{P}^X_{\zeta_{\rm loc}}(p) \sin( p r)/ (pr) $ and $X\in\{\rm tree, 1L\}$.
They result in excluded regions of parameter space, represented respectively as red-crossed, blue-crossed areas.  
The two criteria give similar constraints but, in the OF case where destructive interferences may exist at the tree peak value, the real-space one is both more consistent and more constraining.
We stress that none of these criteria impose that the loop power spectrum be smaller than the tree for all momenta; for both models, there exist $p$ values at which the tree prediction almost cancels (dip~\cite{Balaji:2022zur} or oscillations) and the loop dominates without necessarily signalling a loss of perturbativity, see also~\cite{Franciolini:2023lgy,Ballesteros:2024zdp}.

For the transient USR stage, the theory always remains perturbative for $\mathcal{P}_{\rm peak}^{\rm max} \lesssim 0.1$, with a mild dependence on $\delta N$.
Where a comparison is possible, our one-loop corrections near the peak are comparable in magnitude to those of~\cite{Franciolini:2023lgy}, which only includes (a subset of) cubic interactions and no counter-terms.
They also agree with~\cite{Ballesteros:2024zdp} at large $\delta N$, but not at smaller ones; adopting its different modelling of $\epsilon$, we checked that our results then follow a similar trend, although~\cite{Ballesteros:2024zdp} works in the flat gauge and uses a cut-off regularization scheme.
Finally, our results disagree with published lattice simulations of USR, which currently predict large deviations from tree level around the peak~\cite{Caravano:2024moy,Caravano:2025diq}.
For the OF, perturbativity tightly constrains parameter space, following approximately $\mathcal{P}_{\rm peak}^{\rm max} \gtrsim  10\, \omega^{-5}$.
While consistent with previous works~\cite{Inomata:2022yte,Caravano:2024tlp,Braglia:2026fzp}, our result is more robust and more precise, and covers a wider range in parameter space.

\paragraph*{\bf Conclusions.}
We have presented the first complete calculation of the renormalized one-loop power spectrum of the local curvature perturbation in single-field inflationary models featuring enhanced power at small scales.
This problem has attracted considerable attention in recent years. Our calculation combines a clear connection to the observable with a consistent treatment of IR and UV divergences, backreaction on the background, and all dominant interactions.

We have computed the one-loop correction to the scalar power spectrum at {\em all scales} for two popular models (a transient USR stage and an OF).
We showed that it is small at sufficiently large scales, where gradient and white-noise contributions scale as $p^2$ and $p^3$, respectively, with model-dependent prefactors. The loop can nevertheless be sizeable near the peak.
In the USR realizations studied here, it remains subdominant for tree-level values $\mathcal{P}_{\rm peak}\sim 0.1$, whereas the OF can violate perturbativity already for $\mathcal{P}_{\rm peak}\sim10^{-6}$ for large frequencies $\omega$.

These results have important phenomenological implications: tree-level predictions for the USR power spectrum are adequate in phenomenologically interesting scenarios, whereas models with features deserve further scrutiny not only at the amplitudes required for PBH production~\cite{Byrnes:2025tji} but even at the smaller amplitudes relevant for producing not-quite-PBHs~\cite{Qin:2025ymc,Kumar:2026vev}.

On the one hand, our paper resolves a long-standing debate: {\em small-scale features induce negligible one-loop corrections to the scalar power spectrum at CMB scales}.
On the other, it confirms the model-dependent importance of loop corrections at small scales. This motivates exploring higher orders in perturbation theory and, in parallel, developing alternative non-perturbative methods, such as numerical GR~\cite{Launay:2025kef} or lattice methods~\cite{Caravano:2024tlp,Caravano:2024moy,Caravano:2025diq}—although current methods may not capture genuine quantum contributions to in-in correlators~\cite{Ballesteros:2026evr}, and may be sensitive to UV divergences~\cite{Braglia:2026fzp}.

Our results can guide these efforts. For example, computing the USR power spectrum in the regime studied does not require expensive simulations such as those in~\cite{Caravano:2024moy,Caravano:2025diq}, whereas non-perturbative methods may be needed for models with features that amplify power on subhorizon scales, such as the oscillatory model. 

\onecolumngrid
\clearpage
\twocolumngrid

\paragraph*{\bf Acknowledgments.}
MB has received funding from the European Union’s Horizon 2020 research and innovation
programme under the Marie Sklodowska-Curie grant agreement No 101205460.
AI tools were used to assist with analytical derivations and numerical implementations, as well as for editing the appendices; the authors take full responsibility for the results presented in this work.

\bibliography{biblio-short}

\onecolumngrid
\clearpage
\setcounter{equation}{0}
\renewcommand{\theequation}{S\arabic{equation}}
\renewcommand{\theHequation}{S\arabic{equation}}
\setcounter{section}{0}
\setcounter{secnumdepth}{1}
\renewcommand{\thesection}{\Roman{section}}

\begin{center}
\textbf{\large Supplemental Material}
\end{center}

{In this Supplemental Material, we collect the derivations of a few results in the main text, as well as explicit expressions of a few quantities.  These technical details are not essential to understand the main Letter.}

\section{Explicit expressions for the one-loop integrand}
\label{app:explicit-expressions-all-contrib}

\paragraph{Dimensional regularization.}
Following the notation of the main text, we write the one-loop power spectrum as $P^{\rm 1L}_\pi(p,\tau)=\int_0^\infty\dd k\,F_\delta(k)$.
Continuing the number of spatial dimensions to $d=3+\delta$ introduces three sources of $\delta$-dependence in $F_\delta(k)$.
The first arises from the integration measure over the loop momentum,
\begin{equation}
\int\!\frac{\dd^dk}{(2\pi)^d}=\int_0^\infty\!\dd k\,m_\delta\,k^{2+\delta}\,\big\langle\,\cdot\,\big\rangle_{\hat k}\,,\qquad
m_\delta\equiv\frac{2}{(4\pi)^{d/2}\,\Gamma(d/2)}=\frac{1+n_1\delta}{2\pi^2}+\mathcal{O}(\delta^2)\,,\qquad
n_1=-1+\frac{\gamma_E}{2}-\frac12\ln\pi\,,
\label{eq:SM-measure}
\end{equation}
where $\langle\,\cdot\,\rangle_{\hat k}$ denotes the angular average over the direction of $\vec k$.
This average is trivial for diagrams with a single vertex and reduces to the integral over $s$ introduced in the main text for the diagram with two cubic vertices.
The second arises from the explicit factor $(\mu a)^\delta$ attached to each interaction vertex.
Finally, the mode functions $\pi_k=v_k/z_\delta$ introduce an implicit dependence on $\delta$ through both the internal propagators, entering $I_X(k,\tau_1)$, and the external ones, entering $E_{ab}(\tau,\tau_1)$.
For UV-convergent integrals, we can set $\delta=0$ from the outset, whereas for logarithmically divergent integrals we must retain the $\mathcal O(\delta)$ corrections, which yield finite contributions when multiplied by the UV pole.

\paragraph{Diagrams with a single vertex.}
Quadratic interactions contribute at first order in the in-in expansion.
Contracting the two fields at the vertex with the external legs, their contribution to $\int\dd k\,F_\delta(k)$ is obtained by integrating $a\mathcal{H}^{(2)}_{\rm int}$ over $\tau_1$ with the following replacements:
\begin{equation}
\pi^2\to2E_{00}\,,\qquad\pi\pi'\to2E_{01}\,,\qquad\pi'^2\to2E_{11}\,,\qquad(\partial_i\pi)^2\to2p^2E_{00}\,,
\label{eq:SM-rule}
\end{equation}
where $\pi'=a\dot\pi$.
The quartic vertex also reduces to this form when contracting two of its four legs to form a loop,
\begin{equation}
\pi^2\pi'^2\to\mathcal{I}_{00}\,\pi'^2+\mathcal{I}_{11}\,\pi^2+4\,\mathcal{I}_{01}\,\pi\pi'\,,\qquad
\pi^2(\partial_i\pi)^2\to\mathcal{I}_{00}\,(\partial_i\pi)^2+\mathcal{I}_{\nabla}\,\pi^2\,,
\label{eq:SM-contract}
\end{equation}
where the contraction of $\pi$ with $\partial_i\pi$ vanishes by isotropy.
At the integrand level, replacing $\mathcal{I}_X\to m_\delta k^{2+\delta}I_X$, we obtain
\begin{align}
F_{4,\delta}(k)=m_\delta k^{2+\delta}\!\int_{-\infty}^{\tau}\!\dd\tau_1\,\mu^\delta a^{2+\delta}\epsilon\eta H^4M_{\rm Pl}^2\,\Big\{&\big[\big(2\eta k^2+(\eta+\eta_2)p^2\big)E_{00}+(\eta-\eta_2)E_{11}\big]I_{00}
+4(\eta-\eta_2)E_{01}I_{01}\nonumber\\
&+(\eta-\eta_2)E_{00}\big(I_{11}-I_\nabla\big)\Big\}\,.
\label{eq:SM-F4}
\end{align}
The tadpole-induced vertex~\eqref{eq:tadpole-induced} is already quadratic.
Its coefficients are built from the $\delta c_0$ and $\delta\dot\Lambda_0$ of Eq.~\eqref{eq:tadpole_sol}, which we also take at fixed $k$.
Their time derivatives act on the $I_X$, for which the equation of motion of the {free} modes {in the interaction picture}, $\pi_k''+2(z_\delta'/z_\delta)\pi_k'+k^2\pi_k=0$, gives
\begin{equation}
I_{00}'=2I_{01}\,,\qquad
I_{01}'=I_{11}-I_\nabla-2\frac{z_\delta'}{z_\delta}I_{01}\,,\qquad
\big(I_{11}-I_\nabla\big)'=-4\frac{z_\delta'}{z_\delta}I_{11}-4k^2I_{01}\,,\qquad
\frac{z_\delta'}{z_\delta}=aH\Big(1+\frac\delta2+\frac\eta2\Big)\,.
\label{eq:SM-dI}
\end{equation}
The last relation is the origin of the explicit powers of $\delta$ in
\begin{align}
F_{2,\delta}(k)=m_\delta k^{2+\delta}\!\int_{-\infty}^{\tau}\!\dd\tau_1\,\mu^\delta a^{1+\delta}\epsilon\eta H^3M_{\rm Pl}^2\,\Big\{&-2aH(2+\delta+\eta)k^2E_{00}I_{00}\nonumber\\
&+2\big[E_{11}-(2k^2+p^2)E_{00}-2aH(3+\delta+\eta-\eta_2)E_{01}\big]I_{01}\nonumber\\
&+\big[4E_{01}-aH(6+2\delta+\eta-\eta_2)E_{00}\big]\big(I_{11}-I_\nabla\big)\Big\}\,.
\label{eq:SM-F2}
\end{align}

\paragraph{Diagram with two cubic vertices.}
At second order the in-in formula has two terms, with the two vertices on the same branch of the time contour ($\mathcal{T}$) or on opposite ones ($\mathcal{S}$):
\begin{align}
F_{33,\delta}(k,s)&=m_\delta k^{2+\delta}\,\big[-2\,\mathrm{Re}\,\mathcal{T}+\mathcal{S}\big]\,,
\label{eq:SM-F33}\\
\mathcal{T}&=\int_{-\infty}^{\tau}\!\dd\tau_1\,V^-[X](\tau_1)\int_{-\infty}^{\tau_1}\!\dd\tau_2\,V^+[X](\tau_2)\,,\qquad
\mathcal{S}=\bigg|\int_{-\infty}^{\tau}\!\dd\tau_1\,V^+[X](\tau_1)\bigg|^2\,,\nonumber\\
V^-[X]&=z_\delta^2H\eta\,\Big\{\frac{k^2+q^2+p^2}{2}\,X\,\pi_k\pi_q-X\,\pi_k'\pi_q'-X'\,(\pi_k\pi_q)'\Big\}\,.\nonumber
\end{align}
The internal lines carry momenta $\vec k$ and $\vec q=\vec p-\vec k$, with $q^2=k^2+p^2-2kps$, while $X(\tau_i)\equiv\pi_p(\tau)\pi_p^*(\tau_i)$ denotes the external propagator evaluated at the vertex time $\tau_i$.
The vertex $V^+$ is obtained from $V^-$ by replacing $\pi_k\pi_q\to\pi_k^*\pi_q^*$.
The three terms in $V^-$ correspond to the three possible contractions of the external field with the cubic interaction $a\mathcal{H}^{(3)}_{\rm int}=-\frac12z_\delta^2H\eta\,\pi\,[\pi'^2-(\partial_i\pi)^2]$.
When $\eta\to0$ at early times, as in the models considered here, $\mathcal{T}$ and $\mathcal{S}$ can be combined at $\delta=0$ into a single nested integral over real times,
\begin{equation}
F_{33,0}(k,s)=-\frac{k^2}{\pi^2}\,\mathrm{Re}\int_{-\infty}^{\tau}\!\dd\tau_1\,V^-\big[X-X^*\big](\tau_1)\int_{-\infty}^{\tau_1}\!\dd\tau_2\,V^+[X](\tau_2)\,,
\label{eq:SM-nested}
\end{equation}
where $X-X^*=iE_0$ and $X'-X^{*\prime}=iE_1$ at the outer vertex.
We use this expression for the numerical integration.

\paragraph{Coefficients of the UV part.}
$F^{\rm UV}_\delta$ follows by expanding the internal mode functions using the WKB series of Eq.~\eqref{eq:WKB}.
For single-vertex diagrams, it is enough to expand $I_{00}=1/(2z_\delta^2W_k)$, from which all other $I_X$ can be derived:
\begin{equation}
I_{00}^{\rm UV}=\frac{1}{2z_\delta^2\,k}\bigg[1+\frac{1}{2k^2}\frac{z_\delta''}{z_\delta}+\frac{1}{8k^4}\bigg(3\Big(\frac{z_\delta''}{z_\delta}\Big)^2-\Big(\frac{z_\delta''}{z_\delta}\Big)''\bigg)\bigg]\,,\qquad
I_{01}=\frac12I_{00}'\,,\qquad
I_{11}-I_\nabla=\frac12I_{00}''+\frac{z_\delta'}{z_\delta}I_{00}'\,.
\label{eq:SM-IUV}
\end{equation}
The expansion is pushed one order beyond the main text because of $I_\nabla=k^2I_{00}$.
The diagram with two cubic vertices is the subject of App.~\ref{app:double-cubic}.
The sum of the three contributions gives the $F_0^{[-1]}$ of the main text, and
\begin{align}
F_0^{[1]}&=\int_{-\infty}^\tau\!\dd\tau_1\,\frac{H^2\eta}{16\pi^2}\,\Big[2a^2H^2(2+\eta+\eta\eta_2)E_{00}
+8aH(2+\eta)E_{01}+(4+\eta+2\eta_2)\big(p^2E_{00}-E_{11}\big)\Big]\,,
\label{eq:SM-F1}\\[0.4em]
F_0^{[0]}&=\frac{(H\eta)^2}{64\pi^2z_0^4}\bigg|_\tau\,,
\label{eq:SM-F0}\\[0.4em]
F^{[-1]}_{(1)}&=n_1F^{[-1]}_0+\int_{-\infty}^{\tau}\!\frac{\dd\tau_1}{2\pi^2}\,\bigg\{\bigg[\frac{a^4H^6\eta^2}{64}\Big(12b_0-\eta_2\big[10-6\eta-3\eta^2+12(\eta_2+\eta_3)
+2(\eta_2^2+3\eta_2\eta_3+\eta_3^2+\eta_3\eta_4)\big]\Big)\nonumber\\
&\qquad+\frac{a^2H^4\eta}{96}\Big(24+33\eta+11\eta^2+\eta^3+18\eta_2+11\eta\eta_2+\eta^2\eta_2-\eta\eta_2(\eta_2+\eta_3)\Big)p^2
+\frac{13}{480}H^2\eta^2p^4\bigg]E_{00}
\label{eq:SM-F11}\\
&\qquad+\frac{aH^3\eta^2}{24}\Big[3a^2H^2\big(2b_0-\eta_2(3+\eta+\eta_2+\eta_3)\big)-\eta_2p^2\Big]E_{01}\nonumber\\
&\qquad-\frac{H^2\eta}{96}\Big[3a^2H^2\big(4b_0+(3+\eta)(\eta+2\eta_2)\big)-\eta p^2\Big]E_{11}\bigg\}\,.\nonumber
\end{align}
The first two coefficients correspond to power-law divergences, which do not generate poles in dimensional regularization and only cancel the $k_\star$ dependence of the subtracted integral in Eq.~\eqref{eq:Ploc}.
In particular, $F_0^{[0]}$ is a contact term at the external time $\tau$ that decays as $a^{-4}$.
Finally, $F^{[-1]}_{(1)}$ is the finite contribution accompanying the UV pole, with $n_1F^{[-1]}_0$ arising from the $\mathcal{O}(\delta)$ expansion of $m_\delta$. 

\section{Diagrams with two cubic vertices}
\label{app:double-cubic}

While a quadratic vertex involves a single time integral over the kernels $E_{ab}$ of Eq.~\eqref{eq:SM-rule}, $\mathcal{T}$ in Eq.~\eqref{eq:SM-F33} involves two nested time integrals.
In the UV, the product of the two internal propagators oscillates as $e^{\pm 2ik\tau}$, allowing us to {isolate the UV divergences from }the inner integral through repeated integration by parts.
Each step yields a contribution local in time and suppresses the remainder by one power of $1/k$.
Due thi this, the divergent part of the diagram reduces to that of a quadratic vertex, up to two boundary terms at the external time $\tau$.

\paragraph{Vertices in the WKB regime.}
In the large-$k$ limit, the internal mode functions take the WKB form $\pi_k=e^{-i\Phi_k}/(z_\delta\sqrt{2W_k})$, with $\Phi_k'=W_k$ given by Eq.~\eqref{eq:WKB}, so that
\begin{equation}
\pi_k'=L_k^-\,\pi_k\,,\qquad\pi_k^{*\prime}=L_k^+\,\pi_k^*\,,\qquad L_k^\pm\equiv-\frac{z_\delta'}{z_\delta}-\frac{W_k'}{2W_k}\pm iW_k\,.
\label{eq:SM-L}
\end{equation}
The vertices in Eq.~\eqref{eq:SM-F33} can then be written as the product of a rapidly oscillating phase and a slowly varying amplitude,
\begin{equation}
V^\pm[X]=e^{\pm i\Phi_{kq}}\big(\alpha_0^\pm X+\alpha_1^\pm X'\big)\,,\qquad
\alpha_0^\pm=\frac{H\eta}{2\sqrt{W_kW_q}}\Big[\frac{k^2+q^2+p^2}{2}-L_k^\pm L_q^\pm\Big]\,,\qquad
\alpha_1^\pm=-\frac{H\eta\,(L_k^\pm+L_q^\pm)}{2\sqrt{W_kW_q}}\,,
\label{eq:SM-V}
\end{equation}
where $\Phi_{kq}\equiv\Phi_k+\Phi_q$, with $\Phi_{kq}'=W_k+W_q\simeq 2k$, and $\alpha_a^-=(\alpha_a^+)^*$.

Defining $A\equiv\alpha_0^+X+\alpha_1^+X'$, a single integration by parts  gives
\begin{equation}
\int_{-\infty}^{\tau_1}\!\dd\tau_2\,e^{i\Phi_{kq}}A=\bigg[\frac{e^{i\Phi_{kq}}A}{i(W_k+W_q)}\bigg]_{\tau_1}
-\int_{-\infty}^{\tau_1}\!\dd\tau_2\,e^{i\Phi_{kq}}\,\frac{\dd}{\dd\tau_2}\bigg[\frac{A}{i(W_k+W_q)}\bigg]\,.
\label{eq:SM-ibp}
\end{equation}
The first term is local in time, 
while the second one is the same integral with an amplitude that is smaller by one power of $k$. The amplitude remains a linear combination of $X$ and $X'$ because $X\propto\pi_p^*(\tau_2)$ obeys $X''=-2(z_\delta'/z_\delta)X'-p^2X$.
Iterating these steps, we obtain
\begin{align}
\int_{-\infty}^{\tau_1}\!\dd\tau_2\,V^+[X]&=e^{i\Phi_{kq}}\big[B_0X+B_1X'\big]_{\tau_1}\,,\qquad
B_a=\sum_{j\geq0}B_{j,a}\,,\qquad
B_{0,a}=\frac{\alpha_a^+}{i(W_k+W_q)}\,,
\label{eq:SM-inner}\\
B_{j+1,0}&=\frac{i\,(B_{j,0}'-p^2B_{j,1})}{W_k+W_q}\,,\qquad
B_{j+1,1}=\frac{i\,(B_{j,1}'+B_{j,0}-2\frac{z_\delta'}{z_\delta}B_{j,1})}{W_k+W_q}\,.\nonumber
\end{align}
Expanding at large $k$ and fixed $p$ and $s$, with $q=k-ps+p^2(1-s^2)/(2k)+\dots$, we obtain an asymptotic series for $B_0$ and $B_1$ in powers of $1/k$, whose coefficients are local functions of the background at $\tau_1$. {For the interactions considered here, we need five iterations to isolate the UV divergences and make sure that the remaining terms from the integration by parts are convergent. }  At leading order, we find $\alpha_0^+\simeq H\eta\,k$, $B_0\simeq-\frac{i}{2}H\eta$ and $B_1\simeq-H\eta/(4k)$.

{Our goal is to combine everything into a single time integral.}
The oscillatory phases cancel between the two vertices of $\mathcal{T}$, leaving only  products of the amplitudes.
Defining $\partial\equiv\partial_{\tau_1}$ and  summing over $a,b\in\{0,1\}$,
\begin{equation}
\mathcal{T}=i\int_{-\infty}^{\tau}\!\dd\tau_1\,\mathcal{T}_{ab}\,\partial^aX\,\partial^bX\,,\qquad
i\,\mathcal{T}_{ab}\equiv(\alpha_a^+)^*B_b\,,\qquad
\mathcal{S}=\big|B_a\,\partial^aX\big|^2_{\tau_1=\tau}\,.
\label{eq:SM-T}
\end{equation}
{Let us note two useful properties.} First, $\mathrm{Im}(\partial^aX\,\partial^bX)=\frac12E_{ab}$, so that the real parts of $\mathcal{T}_{ab}$ multiply the kernels of a quadratic vertex.
Second, the recursion implies $\partial_{\tau_1}[B_a^*B_b\,\partial^aX\,\partial^bX]=-2\,\mathrm{Im}\,\mathcal{T}_{ab}\,\partial^aX\,\partial^bX$, so that the imaginary parts contribute only at $\tau_1=\tau$, where they combine with $\mathcal{S}$.
Using the Wronskian, $\mathrm{Im}\,X'(\tau)=1/(2z_\delta^2)$, we find, up to UV-convergent terms,
\begin{equation}
-2\,\mathrm{Re}\,\mathcal{T}+\mathcal{S}=\int_{-\infty}^{\tau}\!\dd\tau_1\,\mathrm{Re}\,\mathcal{T}_{ab}\,E_{ab}
+\sigma\,\frac{|\pi_p|^2}{z_\delta^2}\bigg|_\tau+\frac{|B_1|^2}{2z_\delta^4}\bigg|_\tau\,,\qquad
\sigma\equiv-\mathrm{Im}\big(B_0^*B_1\big)\,.
\label{eq:SM-single}
\end{equation}
The first term contains the kernels of a quadratic vertex at $\tau_1$.
The second is proportional to the tree-level spectrum at $\tau$, and can also be written as  a time integral of the same form because $E_{01}(\tau,\tau)=|\pi_p|^2/z_\delta^2$:
\begin{equation}
\sigma\,\frac{|\pi_p|^2}{z_\delta^2}\bigg|_\tau=\int_{-\infty}^{\tau}\!\dd\tau_1\,\partial_{\tau_1}\big(\sigma E_{01}\big)
=\int_{-\infty}^{\tau}\!\dd\tau_1\Big[\Big(\sigma'-2\frac{z_\delta'}{z_\delta}\sigma\Big)E_{01}+\sigma\,\big(E_{11}-p^2E_{00}\big)\Big]\,.
\label{eq:SM-local}
\end{equation}
The third one does not depend on $p$: it is a contact term at the time $\tau$.

After averaging over $s$, the first two terms of Eq.~\eqref{eq:SM-single} only contain the powers $k$, $k^{-1}$ and $k^{-3}$, and the contact term starts at $k^{-2}$.
Including the integration  measure, these are the terms in $k^{3+\delta}$, $k^{1+\delta}$, $k^{-1+\delta}$ and $k^{\delta}$ respectively.
At leading order, $\mathcal{T}_{00}\simeq-\frac{k}{2}(H\eta)^2$ precisely cancels the contribution of order $k^{3+\delta}$ in $F_{4,\delta}$, arising from $2\eta k^2E_{00}I_{00}$ with $I_{00}\simeq1/(2z_\delta^2k)$, leaving no quartic divergence.
The contact term is $m_0k^2\,|B_1|^2/(2z_0^4)=F_0^{[0]}$.
Combining the remaining contributions with those of $F_{4,\delta}$ and $F_{2,\delta}$, we obtain $F_0^{[1]}$, $F_0^{[-1]}$ and $F^{[-1]}_{(1)}$.
Only the coefficient of $k^{-1+\delta}$ needs to be expanded to first order in $\delta$, accounting for the $\delta$ dependence of $z_\delta$ and the angular averages in $d$ dimensions, $\langle s^2\rangle_{\hat k}=1/d$ and $\langle s^4\rangle_{\hat k}=3/[d(d+2)]$.

{Finally, l}et us briefly discuss why we can use the WKB expansion inside the time integrals.
For the backgrounds considered here, $z_\delta''/z_\delta$ and its derivatives remain bounded at all times prior to a fixed external time $\tau<0$.
Even if the background departs strongly from {SR}, we can always find sufficiently large momenta for which the modes evolve adiabatically throughout the integration interval.
In this regime, $W_k+W_q=2k+\mathcal O(1)$ at fixed $p$ and $s$, and each integration by parts in Eq.~(S15) gains one power of $1/k$.
The decay of $\eta$ in the asymptotic past also ensures that the vertex amplitudes and their derivatives are integrable.
Starting from {a term of order $\mathcal O(k)$}, after $N$ integrations by parts we are left with a remainder of order $\mathcal O(k^{1-N})$, or $\mathcal O(k^{4-N})$ once we include the outer vertex and the integration measure at $\delta=0$.
For $N\geq6$, this remainder gives a UV-convergent integral, allowing us to identify all UV divergences before performing the remaining time integral.
We emphasize that $k_\star$ need not lie in the WKB regime, as we retain the full difference between the integrand and its UV expansion in the numerical integration.
\section{\texorpdfstring{$\delta\epsilon$}{delta epsilon} counter-terms}
\label{app:delta-epsilon}

The tadpole cancellation condition~\eqref{eq:tadpole_sol} Eq.~\eqref{eq:tadpole_sol} {leaves the freedom in the choice of the} function of time $\delta\epsilon(t)$.
We show here that it contribution to  the correlators of $\pi$ reduces to the single quadratic vertex~\eqref{eq:H2deps}, and explain how this vertex removes the UV pole.

{Let us start from the Lagrangian of the counter-terms.}
Using the St\"uckelberg trick, and the conventions of the main text for $\delta\Lambda$, the shifts $c\to c+\delta c$ and $\Lambda\to\Lambda+\delta\Lambda$ add to the following contribution to the Lagrangian density
\begin{equation}
\mathcal{L}_{\rm c.t.}=\mu^\delta a^{3+\delta}\,\Big\{-M_{\rm Pl}^2\,\delta\Lambda(t+\pi)+\delta c(t+\pi)\,\Big[2\dot\pi+\dot\pi^2-\frac{(\partial_i\pi)^2}{a^2}\Big]\Big\}\,.
\label{eq:SM-Lct}
\end{equation}
The terms linear in $\pi$ give $a\mathcal{H}^{(1)}_{\rm int}$, while those quadratic in $\pi$ reproduce Eq.~\eqref{eq:tadpole-induced} for arbitrary $\delta c$ and $\delta\Lambda$, apart from the term proportional to $H\eta\,\delta c$.
The latter appears in the Legendre transform from the cross term between the linear counter-term and the cubic interaction, both of which depend on $\dot\pi$.

\paragraph{A shift of $\epsilon$ and a total derivative.}
We now substitute the terms proportional to $\delta\epsilon$ in Eq.~\eqref{eq:tadpole_sol} into Eq.~\eqref{eq:SM-Lct}.
At linear order in $\pi$, these combine into a total time derivative, explaining why $\delta\epsilon$ drops out of the tadpole condition.
At quadratic order, integrating the $\pi\dot\pi$ term by parts generates a mass term that cancels against the contribution from the shift in $\delta\dot\Lambda$, leaving
\begin{equation}
\Delta\mathcal{L}=\mu^\delta a^{3+\delta}M_{\rm Pl}^2H^2\,\delta\epsilon\,\Big[\dot\pi^2-\frac{(\partial_i\pi)^2}{a^2}\Big]-\frac{\dd\mathcal{B}}{\dd t}\,,\qquad
\mathcal{B}\equiv-\mu^\delta a^{3+\delta}M_{\rm Pl}^2\,\big[2H^2\delta\epsilon\,\pi+\partial_t(H^2\delta\epsilon)\,\pi^2\big]\,,
\label{eq:SM-DL}
\end{equation}
up to $\mathcal{O}(\pi^3)$ and to a mass term suppressed by $\epsilon$.
The first term is $\epsilon\to\epsilon+\delta\epsilon$ in the free Lagrangian.
The second one is the total derivative of a function of $\pi$ and $t$ only.

\paragraph{Fate of the total derivative.}
Such a term shifts the momentum conjugate to $\pi$ but leaves its correlators unchanged, since the similarity transformation that removes it commutes with $\pi$~\cite{Braglia:2024zsl}.
The simplest route is thus to remove it before the Legendre transform.
The linear vertex is then independent of $\delta\epsilon$ and cancels the tadpole from the cubic interaction at the operator level, just as for $\delta\epsilon=0$. The first term in Eq.~\eqref{eq:SM-DL} gives the additional quadratic vertex~\eqref{eq:H2deps}, alongside Eq.~\eqref{eq:tadpole-induced}.

The same result is reached, less directly, if the total derivative is kept~\cite{Braglia:2024zsl}.
The terms in $\delta\epsilon$ of the Hamiltonian then are 
\begin{equation}
a\mathcal{H}^{(2)}_{{\rm int},\delta\epsilon}+\mu^\delta a^{4+\delta}M_{\rm Pl}^2H^2\,2H\eta\,\delta\epsilon\,\pi\dot\pi+\frac{\dd\mathcal{B}}{\dd\tau}\,,
\label{eq:SM-Hkept}
\end{equation}
where the second one is the cross term mentioned above.
Eq.~\eqref{eq:tadpoles} is unchanged, since $E_1=\partial_{\tau_1}E_0$ and $E_0(\tau,\tau)=0$.
But the linear vertex no longer cancels the tadpole of the cubic vertex as an operator, and its non-1PI diagram with the cubic vertex does not vanish.
It is the insertion of the equal-time commutator
\begin{equation}
i\,\Big[\!\int\!\dd^dx\,\mathcal{B}\,,\int\!\dd^dy\,a\mathcal{H}^{(3)}_{\rm int}\Big]
=-\!\int\!\dd^dx\,\mu^\delta a^{4+\delta}M_{\rm Pl}^2H^2\,2H\eta\,\delta\epsilon\,\pi\dot\pi\,,
\label{eq:SM-comm}
\end{equation}
which follows from $i[\int\!\dd^dx\,\mathcal{B},\dot\pi]=\delta\epsilon/\epsilon$: with the shifted momentum, the operator $\dot\pi\propto p_\pi$ of the vertices has the expectation value $\delta\epsilon/\epsilon$ although $\langle\pi\rangle=0$.
This cancels the term in $\pi\dot\pi$ of Eq.~\eqref{eq:SM-Hkept} at each time, and $a\mathcal{H}^{(2)}_{{\rm int},\delta\epsilon}$ is left.

\paragraph{Cancellation of the pole.}
Applying the rull~\eqref{eq:SM-rule}, to the vertex~\eqref{eq:H2deps} we obtain a contribution to $\int\dd k\,F_\delta(k)$ given by the integral over $\tau_1$ of $2\mu^\delta a^{2+\delta}M_{\rm Pl}^2H^2\,\delta\epsilon\,(p^2E_{00}-E_{11})$.
For the  choice $\delta\epsilon$ of the main text, the coefficient of $p^2E_{00}-E_{11}$ is
\begin{equation}
2\mu^\delta a^{2+\delta}M_{\rm Pl}^2H^2\,\delta\epsilon=\frac{(\mu a)^\delta}{\delta}\,\frac{a^2H^4}{32\pi^2}\,\eta(\eta+2\eta_2)\,b_0
=\Big[\frac1\delta+\ln(\mu a)+\mathcal{O}(\delta)\Big]\,\frac{a^2H^4}{32\pi^2}\,\eta(\eta+2\eta_2)\,b_0\,,
\label{eq:SM-pole}
\end{equation}
which  is the integrand of $F^{[-1]}_0$ in Eq.~\eqref{eq:pole-coeff}, times $1/\delta+\ln[\mu a(\tau_1)]$.
The term in $1/\delta$ cancels the pole $-F^{[-1]}_0/\delta$ of the loops at each time $\tau_1$, while the logarithm combines with the loop contribution  $-F^{[-1]}_0\ln k_\star$ to give the last line of Eq.~\eqref{eq:Ploc}.
Notice that $\ln(\mu a)$ arises entirely from the counter-term.
In the loop diagrams, the factor $(\mu a)^\delta$ at each vertex cancels against the factor $z_\delta^{-2}$ from the internal propagators, leaving no such logarithm in $F^{[-1]}_{(1)}$.
This cancellation does not occur for the counter-term vertex, which has no internal propagators.
Since the same kernels $E_{ab}$ enter both contributions, their $\delta$ dependence cancels together with the UV pole.
Finally, changing the renormalization scale from $\mu$ to $\mu'$ amounts to a finite shift $\delta\epsilon=[H^2\eta(\eta+2\eta_2)b_0/(64\pi^2M_{\rm Pl}^2)]\ln(\mu'/\mu)$.

\section{Modelling the features in the slow-roll parameters}
\label{app:models}

The profiles $\epsilon_{\rm USR}(N)$ and $\epsilon_{\rm res}(N)$ are given in the main text, with $N=\ln[a/a(0)]$.
We give here the parameters $\eta$ and $\eta_2$ that follow from them, the window function, and the values used in the figures; $\eta_3$ and $\eta_4$, which enter Eq.~\eqref{eq:SM-F11}, are obtained in the same way.
In both models $\epsilon_0=10^{-6}$, and the spectrum before the feature is $H^2/(8\pi^2\epsilon_0M_{\rm Pl}^2)=1.41\times10^{-9}$.

\paragraph{Transient USR.}
Following~\cite{Franciolini:2023lgy}, three transitions of common width $\delta N$, centered at $N_1<N_2<N_3$, connect stages with $\eta\simeq0,-p,+r,0$, where $p,r>0$:
\begin{align}
\eta_{\rm USR}(N)&=-\frac p2\tanh\!\Big(\frac{N-N_1}{\delta N}\Big)+\frac{p+r}{2}\tanh\!\Big(\frac{N-N_2}{\delta N}\Big)-\frac r2\tanh\!\Big(\frac{N-N_3}{\delta N}\Big)\,,
\label{eq:SM-etaUSR}\\
\eta_{2,{\rm USR}}(N)&=\frac{-p\,\operatorname{sech}^2[(N-N_1)/\delta N]+(p+r)\operatorname{sech}^2[(N-N_2)/\delta N]-r\,\operatorname{sech}^2[(N-N_3)/\delta N]}{2\,\delta N\,\eta_{\rm USR}(N)}\,.
\label{eq:SM-eta2USR}
\end{align}
We impose $r(N_3-N_2)=p(N_2-N_1)$, so that $\epsilon$ tends to $\epsilon_0$ both at early and at late times.
The benchmark of Fig.~\ref{fig:powerspectrum} has $p=7$, $r=1$, $\delta N=0.45$ and $N_2-N_1=1.743$, which gives $\mathcal{P}_{\rm peak}=10^{-3}$.
In Fig.~\ref{fig:param_scan}, $\delta N$ varies between $0.05$ and $0.8$ and $N_2-N_1$ between $1$ and $3.25$, with the same $p$ and $r$.

\paragraph{Oscillatory feature.}
The oscillations are switched on at $N=0$ and off at $N=D$, over $w$ e-folds, by the window
\begin{equation}
{\mathcal{W}}(N)=\frac14\Big[1+\tanh\!\Big(\frac Nw\Big)\Big]\Big[1+\tanh\!\Big(\frac{D-N}{w}\Big)\Big]\,,
\label{eq:SM-W}
\end{equation}
so that
\begin{align}
\eta_{\rm res}(N)&=A_{\rm R}\big[{\mathcal{W}}'\cos(\omega N+\phi)-\omega {\mathcal{W}}\sin(\omega N+\phi)\big]\,,
\label{eq:SM-etares}\\
\eta_{2,{\rm res}}(N)&=\frac{\big({\mathcal{W}}''-\omega^2{\mathcal{W}}\big)\cos(\omega N+\phi)-2\omega {\mathcal{W}}'\sin(\omega N+\phi)}{{\mathcal{W}}'\cos(\omega N+\phi)-\omega {\mathcal{W}}\sin(\omega N+\phi)}\,,
\label{eq:SM-eta2res}
\end{align}
where, in this appendix only, a prime on ${\mathcal{W}}$ is a derivative with respect to $N$:
\begin{equation}
{\mathcal{W}}'=\frac{ {\mathcal{W}}}{w}\Big[\tanh\!\Big(\frac{D-N}{w}\Big)-\tanh\!\Big(\frac Nw\Big)\Big]\,,\qquad
{\mathcal{W}}''=\frac{{\mathcal{W}}'^2}{ {\mathcal{W}}}-\frac{ {\mathcal{W}}}{w^2}\Big[\operatorname{sech}^2\!\Big(\frac Nw\Big)+\operatorname{sech}^2\!\Big(\frac{D-N}{w}\Big)\Big]\,.
\label{eq:SM-dW}
\end{equation}
The benchmark of Fig.~\ref{fig:powerspectrum} has $\omega=10$, $A_{\rm R}=1.901$, $D=2$, $w=0.1$ and $\phi=0$, which gives $\mathcal{P}_{\rm peak}=10^{-3}$.
In Fig.~\ref{fig:param_scan}, $\omega$ varies between $5$ and $40$ and $A_{\rm R}$ sets $\mathcal{P}_{\rm peak}$, with the same $D$, $w$ and $\phi$.
The scale $p_{\rm ini}$ of Fig.~\ref{fig:powerspectrum} is $a(N_1)H$ for the transient USR and $a(0)H$ for the {OF}.

\end{document}